\documentclass[sigconf]{acmart}

\usepackage[most]{tcolorbox}
\usepackage{booktabs}
\usepackage{amsmath}
\usepackage{amsfonts}

\usepackage{amssymb}
\usepackage{mathrsfs}
\usepackage{graphicx}
\usepackage{dblfloatfix}
\usepackage{multirow}
\usepackage{algorithm}
\usepackage{algpseudocode}
\usepackage{multicol}
\usepackage{enumitem}
\usepackage{subcaption}
\usepackage{tabularx}
\usepackage{array}
\usepackage{float}
\usepackage{balance}
\usepackage{xspace}
\usepackage{color}
\usepackage{pgfplots}
\usepgfplotslibrary{groupplots}
\pgfplotsset{compat=1.18}

\newcommand{\method}{S2T-PO\xspace}

\makeatletter
\newcommand{\addauthornotetext}[1]{%
  \if@ACM@anonymous\else
    \g@addto@macro\@authornotes{%
      \stepcounter{footnote}\footnotetext{#1}}%
  \fi
}
\makeatother

\copyrightyear{2027}
\acmYear{2027}
\setcopyright{cc}
\setcctype{by-nc-nd}
\acmConference[KDD 2027]{Proceedings of the 33rd ACM SIGKDD Conference on Knowledge Discovery and Data Mining V.1}{August 1--5, 2027}{San Jose, CA, USA.}
\acmBooktitle{Proceedings of the 33rd ACM SIGKDD Conference on Knowledge Discovery and Data Mining V.1 (KDD 2027), August 1--5, 2027, San Jose, CA, USA}
\acmISBN{979-8-4007-3134-1/2027/08}
\acmDOI{10.1145/3862868.3871313}

\begin{document}

\title{From Sessions to Tokens: Pathwise Credit Assignment for Long-Term User Engagement in Generative Recommendation}

\author{Kaifeng Guo}
\authornotemark[1]

\affiliation{%
  \institution{City University of Hong~Kong}
  \city{Hong~Kong}
  \country{China}}
\email{kaifenguo2-c@my.cityu.edu.hk}

\author{Yu Rong}
\authornotemark[1]
\affiliation{%
  \institution{Kuaishou Technology}
  \city{Beijing}
  \country{China}}
\email{rongyu03@kuaishou.com}

\author{Yukang Liang}
\affiliation{%
  \institution{Kuaishou Technology}
  \city{Beijing}
  \country{China}}
\email{liangyukang@kuaishou.com}

\author{Jingtong Gao}
\affiliation{%
  \institution{City University of Hong~Kong}
  \city{Hong~Kong}
  \country{China}}
\email{jt.g@my.cityu.edu.hk}

\author{Wenlin Zhang}
\affiliation{%
  \institution{City University of Hong~Kong}
  \city{Hong~Kong}
  \country{China}}
\email{wl.z@my.cityu.edu.hk}

\author{Xialong Liu}
\affiliation{%
  \institution{Kuaishou Technology}
  \city{Beijing}
  \country{China}}
\email{liuxialong2007@sina.com}

\author{Peng Jiang}
\orcid{0009-0000-7636-6453}
\affiliation{%
  \institution{Kuaishou Technology}
  \city{Beijing}
  \country{China}}
\email{jiangpeng11@kuaishou.com}

\author{Qingpeng Cai}
\authornotemark[2]
\affiliation{%
  \institution{Kuaishou Technology}
  \city{Beijing}
  \country{China}}
\email{caiqingpeng@kuaishou.com}

\author{Xiangyu Zhao}
\authornotemark[2]
\affiliation{%
  \institution{City University of Hong~Kong}
  \city{Hong~Kong}
  \country{China}}
\email{xianzhao@cityu.edu.hk}

\addauthornotetext{Kaifeng Guo and Yu Rong contributed equally to this work.}
\addauthornotetext{Qingpeng Cai and Xiangyu Zhao are corresponding authors.}

\makeatletter
\if@ACM@anonymous
  \renewcommand{\shortauthors}{Anonymous Author(s)}
\else
  \renewcommand{\shortauthors}{Kaifeng Guo et al.}
\fi
\makeatother

\begin{abstract}
Optimizing long-term user engagement poses a fundamental credit assignment problem in generative recommendation.
Generative recommenders make decisions one token at a time, yet the effects of these decisions unfold over an entire session.
Assigning the same credit to every token can therefore reinforce poor decisions on a successful page and penalize useful decisions on a page that performs poorly overall.
To this end, we propose \textbf{S}ession-to-\textbf{T}oken \textbf{P}olicy \textbf{O}ptimization (\textbf{S2T-PO}), a post-training framework that connects session-level feedback to individual token decisions.
Specifically, S2T-PO traces how each token in an item's semantic identifier (SID) contributes to the estimated long-term value of a page.
This pathwise credit assignment allows the model to reinforce useful decisions even on less preferred pages while preserving the overall advantage of each page.
Compared with the strongest baseline in each setting, S2T-PO improves Total Reward by 2.38\%--3.94\% on three KuaiSim benchmarks and Exit Page by 1.69\%--3.46\% on two Agent4Rec benchmarks.
In a seven-day A/B test at Kuaishou, Advertiser Value rose by 2.56\% for ads in mini-games and 9.36\% for ads in the novel reader.
Since September 2026, S2T-PO has been fully deployed across multiple advertising scenarios at Kuaishou, serving \textbf{over 300 million ad retrieval requests per day} on advertising inventory with daily ad spend exceeding \textbf{RMB 10 million}.
\end{abstract}



\maketitle

\newcommand{\kddavailabilityurl}{https://doi.org/10.5281/zenodo.25488510}
\ifdefempty{\kddavailabilityurl}{}{%
  \begingroup\small\noindent\raggedright
  \textbf{Resource Availability:}\\
  The S2T-PO source code is available on \href{https://github.com/Applied-Machine-Learning-Lab/KDD2027-S2TPO}{\underline{GitHub}} and archived on
  Zenodo at \url{\kddavailabilityurl}.\par
  \endgroup
}

\section{Introduction}
\label{sec:introduction}

Generative recommendation casts large-scale item retrieval as an
autoregressive sequence generation task~\citep{rajput2024tiger,geng2022p5,onerec,dsi}.
By representing each item as a short sequence of tokens called a
Semantic Identifier (SID), a generative recommender can narrow the
set of candidate items with each decoding step~\citep{rajput2024tiger,tdm,letter}.
Recent advances have extended this approach from retrieving individual
items to generating entire pages of recommendations~\citep{onerec}.
An item's value on a page depends on its neighbors and on how
the page influences subsequent user interactions~\citep{jannach2023mors,zou2019longterm,recsim,kuaisim}.

These subsequent interactions provide a signal of long-term user
engagement. Because multiple items on a page jointly shape this
signal, attributing it to individual SID decisions poses a fundamental
\textbf{credit assignment problem}. A user
interacts with the items on a page, while the generator makes a
series of token decisions for each item~\citep{onerec,rajput2024tiger}. The consequences of these
decisions may only become apparent several pages later~\citep{zou2019longterm}. A single
session return therefore provides little indication of which decisions
to reinforce and which to revise~\citep{pignatelli2024temporal}. 
For example, a football highlight may sustain a viewer's interest
on a page of diverse sports videos but add little to a page that
already contains several clips of the same goal. Even within the
identifier of a single video, an early token may select a relevant
group of clips while a later token selects a redundant one. Assigning
the same penalty to every token on a poorly performing page would
discourage both choices, including the one that identified the
viewer's interest in football.

Existing methods address different parts of this problem.
SID generators are typically trained by next-token imitation on logged
sequences, while recent post-training methods mainly optimize immediate
outcomes or sequence-level preferences~\citep{rajput2024tiger,geng2022p5,
onerec,sdpo,sprec,rere}. HRPO assigns credit to SID tokens using prefix
utilities estimated from item feedback~\citep{guo2026hrpo}.
Long-term recommendation methods account for subsequent interactions
but mainly optimize item-level, page-level, or continuous-action
policies~\citep{zhao2018listwise,zou2019longterm,christakopoulou2019slateq}.
Bridging this \textbf{session-to-token credit gap} requires identifying
the contribution of each decoding decision to long-term engagement
in the context of the other items on the page.

Two challenges arise when learning from this feedback.
(1) \textbf{Page-to-token credit.}
A complete-page value does not reveal the contributions of individual
SID decisions~\citep{christakopoulou2019slateq,vineppo}. Moreover, a generator can exploit optimistic estimates for pages
poorly represented in the training data~\citep{levine2020offline,fujimoto2019bcq,kumar2020cql,yu2020mopo}.
Reliable attribution therefore depends on the quality of long-term
value estimates for both familiar and rarely observed pages.
(2) \textbf{Cross-level credit consistency.}
The page advantage determines whether a complete page should be promoted
or suppressed~\citep{shao2024deepseekmath}, whereas local credits identify
valuable SID decisions~\citep{foerster2018counterfactual,guo2026hrpo,vineppo}.
These signals can disagree. Reinforcing every decision on a successful
page can reward a poor choice, just as penalizing an entire page can
discourage a useful one. A learning signal for individual tokens must
account for both their local contributions and the overall quality
of the page.

To address these challenges, we propose
\textbf{S}ession-to-\textbf{T}oken
\textbf{P}olicy \textbf{O}ptimization (\textbf{S2T-PO}), a
\textbf{pathwise post-training framework} for long-term generative
recommendation. Our key insight is that the advantage of a page
determines how much credit it receives but leaves open how to
distribute that credit among its tokens. S2T-PO assigns
credit to individual SID decisions in the context of the other
items on the page. It can thus reinforce a useful decision on a
poorly performing page while preserving the page's total advantage.
In the sports example, the generator can learn to favor football
highlights for this viewer while discouraging another replay of
the same goal, even when the viewer ends the session.

We evaluate S2T-PO in three KuaiSim and two Agent4Rec settings spanning
short-video, movie, and e-commerce
recommendation~\citep{kuairand,harper2015movielens,hou2024bridging}.
Relative to the strongest baseline for each metric and setting,
S2T-PO improves Total Reward by 2.38\%--3.94\% in KuaiSim and
Exit Page by 1.69\%--3.46\% in Agent4Rec.
Controlled rollouts show that the credits assigned by S2T-PO
track changes in long-term return at both the item and token levels.
Across the three KuaiRand datasets, the Spearman correlations between
item credits and changes in session return range from 0.58 to 0.63.
On KuaiRand-Pure, the Spearman correlation between token credits
and changes in discounted return across successive SID prefixes
is $0.55$, with a 95\% confidence interval of $[0.40,0.67]$.

In a seven-day A/B test at Kuaishou, Advertiser Value rose by
2.56\% in mini-games and 9.36\% in the novel reader. Exposure and
cost each increased by less than 1\% in both settings. S2T-PO
runs without online critics in three settings that saw
\textbf{over \mbox{900 million} ad impressions} in one day.
We make four key contributions.
\begin{itemize}[
    leftmargin=*,
    itemsep=0pt,
    topsep=2pt,
    parsep=0pt,
    partopsep=0pt
]
    \item
    We formulate session-to-token credit assignment, a fundamental
    new problem in long-term generative recommendation. It asks
    which SID decisions to reinforce given a single session return.

    \item
    We introduce S2T-PO, a new pathwise post-training paradigm.
    It can reinforce one token and penalize another within the
    same SID while provably preserving the page advantage.

    \item
    We rigorously evaluate S2T-PO against 13 baselines. It ranks
    first in session length on all five datasets and in reward per
    page on all three KuaiSim datasets.

    \item
    We successfully deployed S2T-PO at industrial scale in Kuaishou's
    mini-games, novel reader, and short dramas without changing
    downstream ranking or blending. Ads in these settings reached
    over \mbox{\textbf{45 million}} distinct accounts in a single day.
\end{itemize}

\textbf{Significance.} Our work marks a significant advance in long-term
generative recommendation by demonstrating that the granularity of user
feedback need not limit the granularity of learning. By bridging
session-level outcomes and individual token decisions, S2T-PO establishes
a new paradigm for fine-grained credit assignment. This advancement
paves the way for a new generation of generative recommenders capable of
learning from delayed user feedback, with far-reaching implications for
personalization and long-term user engagement at industrial scale.

\section{Preliminaries}
\label{sec:prelim}

We formulate long-term page recommendation and introduce the SID-based
generator used as the starting policy for post-training.

\subsection{Long-Term Page Recommendation}
\label{subsec:long_term_page_recommendation}

\looseness=-1 We view each recommendation session as a finite-horizon MDP
\citep{sutton2018rl}. For a session ending at step $T$, index its requests by
$t=1,\ldots,T$. At step $t$, $X_t$ summarizes the user and interaction
history, and the recommender presents $N$ ordered items
$i_{t,1},\ldots,i_{t,N}$ from the catalog $\mathcal I$. User feedback yields
the immediate reward $r_t$ and determines the context $X_{t+1}$ for the next request.
After exposure, $b_{t,k}^{(m)}$ records item $k$'s feedback of type $m$.
Let $M$ be the number of behavior types and $\omega_m$ the contribution of
type $m$, which may be negative for undesirable feedback. The immediate
reward for the displayed page is
\begin{equation}
    r_t
    =
    \frac{1}{N}
    \sum_{k=1}^{N}
    \sum_{m=1}^{M}
    \omega_m b_{t,k}^{(m)}.
    \label{eq:page_reward}
\end{equation}
For discount factor $\gamma\in[0,1]$, the return from step $t$ is
\begin{equation}
    R_t
    =
    \sum_{j=t}^{T}
    \gamma^{j-t}r_j.
    \label{eq:session_return}
\end{equation}
Unlike $r_t$, $R_t$ captures both the current response and subsequent
session engagement. We train the critics to predict $R_t$. For evaluation,
Total Reward sums the immediate rewards over the entire session
without discounting future interactions.

\subsection{Generating Items and Assembling Pages}
\label{subsec:sid_page_policy}

Following TIGER~\citep{rajput2024tiger}, we represent each item
$i\in\mathcal I$ by a Semantic Identifier (SID) with $L$ tokens:
\begin{equation}
    \mathbf y(i)
    =
    \bigl(y_1(i),\ldots,y_L(i)\bigr).
    \label{eq:sid_definition}
\end{equation}
Earlier SID tokens specify coarse semantic regions, while later tokens
refine the item identity.

At depth $\ell$, the policy $\pi_\theta$ predicts token $y_\ell(i)$ from
prefix $h_\ell(i)$, which contains the request context and preceding SID
tokens; $\theta$ denotes the policy parameters.
Decoding follows a valid-SID trie so that every completed path maps to an
item. At each request, trie-constrained decoding produces a ranked
pool of valid item proposals, excluding consumed and invalid items.
A complete page is assembled by selecting $N$ distinct items from this
pool. During post-training, multiple complete pages can be constructed
from the same pool for within-context comparison. Each page therefore
contains $N$ generated items and $NL$ SID decisions.

We stack the $N$ item SIDs into the page tensor
$\mathbf Y_t\in\mathbb N^{N\times L}$.
Thus, bold lowercase $\mathbf y$ denotes one item's SID, whereas bold
uppercase $\mathbf Y$ denotes a complete page of SIDs.
The pair $(k,\ell)$ identifies SID depth $\ell$ of the item in page
slot $k$.

\subsection{Long-Term Post-Training of SID Generators}
\label{subsec:ntp_to_long_term}

The SID generator is initialized by teacher-forced next-token
prediction (NTP) on logged interactions $\mathcal D_{\mathrm{log}}$:
\begin{equation}
    \mathcal L_{\mathrm{NTP}}(\theta)
    =
    -\mathbb E_{\mathcal D_{\mathrm{log}}}
    \left[
        \sum_{\ell=1}^{L}
        \log
        \pi_\theta
        \left(
            y_\ell(i)
            \mid
            h_\ell(i)
        \right)
    \right].
    \label{eq:ntp_objective}
\end{equation}
This yields an initial policy $\pi_0$ that reliably generates valid and
relevant items, but token likelihood alone does not distinguish pages by
their long-term outcomes.

Starting from $\pi_0$, the long-term learning objective is to improve
the expected discounted return over a complete session:
\begin{equation}
    \mathcal J_{\mathrm{LT}}(\theta)
    =
    \mathbb E_{\pi_\theta}
    \left[
        R_1
    \right],
    \label{eq:long_term_objective}
\end{equation}
where the expectation is over sessions induced by $\pi_\theta$, and $R_1$
is the discounted return defined in Equation~\eqref{eq:session_return}. This objective
specifies the learning goal rather than directly differentiating the
discrete page-assembly process. The central difficulty is granularity:
$R_t$ evaluates a displayed page together with its future consequences,
whereas the generator is updated through the $NL$ SID decisions that
produce that page. The following section addresses this gap through
conservative page evaluation, within-context candidate comparison, and
pathwise token credit.

\begin{figure*}[t]
    \centering
    \includegraphics[width=0.80\textwidth]{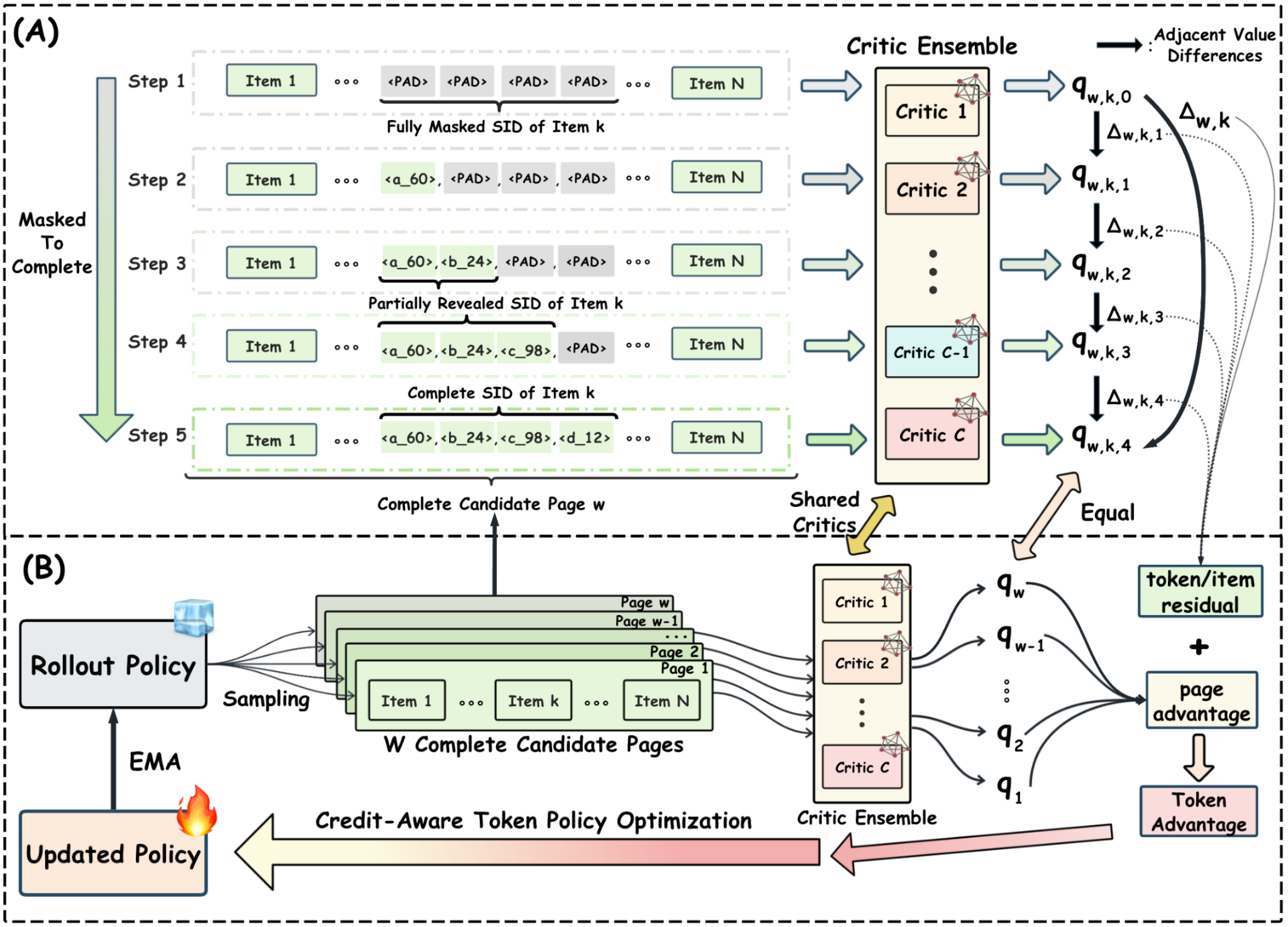}
    \caption{Overview of \method. (A) For item $k$ on page $w$, the four arrows between successive values give the token
    credits $\Delta_{w,k,\ell}$. The difference between the endpoints gives the item credit $\Delta_{w,k}$.
    (B) The final value in (A) is also the score $q_w$ used to compare page $w$ with the other candidates.
    Both branches contribute to the token advantages used for policy optimization.}
    \Description{The top panel shows five views of the same page. Four PAD tokens in one item slot are replaced by the item's SID tokens one at a time. The bottom panel shows a stack of candidate pages feeding the same critics. The page and token credit branches join at the policy update, and an EMA arrow leads back to the rollout policy.}
    \label{fig:s2tpo_framework}
\end{figure*}

\section{Methodology}
\label{sec:method}

\subsection{Framework Overview}
\label{subsec:framework_overview}

Figure~\ref{fig:s2tpo_framework}(A) shows how \method assigns credit
to individual SID tokens. We trace one path for each item on page $w$,
masking its SID and revealing its tokens in order while holding
the other items fixed. At each step, critics trained on session returns
score the page by subtracting a disagreement penalty from their
mean prediction. The change in score gives the newly revealed
token its credit.

All $N$ paths end at the same complete-page score $q_w$.
In panel~(B), we use $q_w$ to compare page $w$ with the other
candidates proposed by the rollout policy for the same user context.
Normalizing the scores within this group yields the page advantage $A_w$.

We add the centered and scaled token credits to equal shares of the
page advantage. Thus, the page advantage determines the sum of the
token advantages, while pathwise credits determine their differences.
We update the generator using these token advantages and refresh
the rollout policy with an exponential moving average (EMA) of
the generator's parameters after each round.

\subsection{Conservative Long-Term Page Critic}
\label{subsec:conservative_page_value}

Long-term value estimates can be optimistic under noisy or weakly supported
data~\citep{levine2020offline,kumar2020cql,yu2020mopo}. A single critic may
therefore overvalue weakly supported pages. We use a
bootstrap critic ensemble for both branches in
Figure~\ref{fig:s2tpo_framework}, penalizing disagreement when scoring
complete pages in panel~(B) and partial pages in panel~(A). Specifically, we construct
the page-level SID tensor $\mathbf Y_t$ for the page displayed at step $t$
and form $\mathcal D_Q=\{(X_t,\mathbf Y_t,R_t)\}$, where $R_t$ is its
long-term return. Let $c=1,\ldots,C$ index the critics, and let
$\mathcal D_Q^{(c)}$ be the bootstrap sample used by critic $Q_c$. Each
independently initialized member uses unit-threshold Huber regression:
\begin{equation}
    \mathcal L_{\mathrm{page}}^{(c)}
    =
    \mathbb E_{(X_t,\mathbf Y_t,R_t)\sim\mathcal D_Q^{(c)}}
    \left[
        \operatorname{Huber}
        \bigl(Q_c(X_t,\mathbf Y_t)-R_t\bigr)
    \right].
    \label{eq:critic_training}
\end{equation}
Training also calibrates the partial SID states queried during attribution.
Appendix~\ref{app:critic_calibration} describes the complete objective
and how we construct targets for partial pages.

We omit the time index $t$ for pages from the same request.
For a fixed context--page pair $(X,\mathbf Y)$ and uncertainty coefficient
$\beta\geq0$, the conservative ensemble value is
\begin{equation}
\begin{aligned}
    Q(X,\mathbf Y)
    ={}&\operatorname{mean}\bigl(
        \{Q_c(X,\mathbf Y)\}_{c=1}^{C}
    \bigr)\\
    &-\beta\operatorname{std}\bigl(
        \{Q_c(X,\mathbf Y)\}_{c=1}^{C}
    \bigr).
\end{aligned}
    \label{eq:conservative_page_value}
\end{equation}
The ensemble mean estimates page utility, while the disagreement penalty reduces
optimism. We use $Q$ for both branches: complete-page scores $q_w$ establish
the global preference, and partial-page scores $q_{w,k,\ell}$ expose local
credit. We first use the complete-page scores to construct a context-matched
comparison signal.

\subsection{Group-Relative Page Advantage}
\label{subsec:full_page_comparison}

Existing preference methods compare complete sequences, but absolute scores
vary across contexts and itemwise comparisons miss page interactions
\citep{rafailov2023dpo,shao2024deepseekmath}. The challenge is to obtain
context-calibrated preferences without decomposing pages prematurely. We therefore compare complete
pages for the same context using group-relative normalization, as shown in
panel~(B) of Figure~\ref{fig:s2tpo_framework}.
At each round, we set
$\pi_{\mathrm{old}}\leftarrow\pi_{\mathrm{roll}}$ and freeze it. Given $X$,
the frozen policy forms a shared valid-item pool by trie-constrained beam
search and constructs $W$ pages. Let $\mathbf Y_w$ denote the SID tensor of
page $w$. Each page contains $N$ distinct items drawn without replacement.
We score each candidate by
\begin{equation}
    q_w
    =
    Q\bigl(X,\mathbf Y_w\bigr).
    \label{eq:complete_page_value}
\end{equation}
The $W$ scores form a context-matched group. Let $\mu$ and $\sigma$ be their
population mean and standard deviation. With stabilizer
$\epsilon_{\mathrm{grp}}>0$, the page advantage is
\begin{equation}
    A_w
    =
    \frac{q_w-\mu}{\sigma+\epsilon_{\mathrm{grp}}}.
    \label{eq:page_group_advantage}
\end{equation}
The sign of $A_w$ determines whether page $w$ is promoted or suppressed
within its group. Panel~(A) next identifies the responsible items and SID
decisions.

\subsection{Pathwise Credit Transport}
\label{subsec:hierarchical_credit_assignment}

Sequence-level RL commonly assigns one outcome to a complete sequence,
obscuring credit across page--item--SID decisions
\citep{williams1992simple,bahdanau2017actorcritic}. This granularity gap hides
the decisions responsible for long-term utility. We therefore trace a
masked-to-complete value path for every item, as shown in panel~(A) of
Figure~\ref{fig:s2tpo_framework}.

Let $\mathbf y_{w,k}=(y_{w,k,1},\ldots,y_{w,k,L})$ be the SID of item
$k$ in page $w$. Keeping the context and all other items fixed, we replace
this SID with PAD tokens and reveal its original tokens from left to right.
Let $\mathbf Y_{w,k}^{(\ell)}$ denote the resulting partial page after
revealing the first $\ell$ tokens, and define its value as
$q_{w,k,\ell}=Q(X,\mathbf Y_{w,k}^{(\ell)})$. For readability, let
$y_\ell=y_{w,k,\ell}$. The value path is
\begin{equation}
    \underbrace{
        [\mathtt{PAD},\ldots,\mathtt{PAD}]
    }_{q_{w,k,0}}
    \rightarrow
    \underbrace{
        [y_1,\mathtt{PAD},\ldots,\mathtt{PAD}]
    }_{q_{w,k,1}}
    \rightarrow\cdots\rightarrow
    \underbrace{
        [y_1,\ldots,y_L]
    }_{q_{w,k,L}=q_w}.
    \label{eq:hierarchical_value_path}
\end{equation}
Only item $k$ changes, and
$q_{w,k,L}=q_w$ anchors the local path to the complete-page score used in
the group comparison.

The difference between the endpoints gives the item credit,
while successive differences give the token credits:
\begin{equation}
    \left\{
    \begin{aligned}
        \Delta_{w,k}
        &=
        q_{w,k,L}-q_{w,k,0},\\
        \Delta_{w,k,\ell}
        &=
        q_{w,k,\ell}-q_{w,k,\ell-1}.
    \end{aligned}
    \right.
    \label{eq:credit_assignment}
\end{equation}
The token credits sum to the item credit (Appendix~\ref{app:hierarchical_conservation}).
The shared critic fits page returns and uses equal shares of each
item's return as soft calibration targets (Appendix~\ref{app:critic_calibration}).
It evaluates each prefix separately, so successive value increments can differ.

These contributions identify locally valuable decisions, but their raw
levels should not alter the page's aggregate preference. Let
$\bar\Delta_w=(NL)^{-1}\sum_{k=1}^{N}\sum_{\ell=1}^{L}\Delta_{w,k,\ell}$
be their page mean, and let $Z>0$ be the shared actor-batch scale defined in
Appendix~\ref{app:dual_conservation}. We center and normalize the
contributions to obtain
\begin{equation}
    \delta_{w,k,\ell}
    =
    \frac{
        \Delta_{w,k,\ell}-\bar\Delta_w
    }{Z}.
    \label{eq:hierarchical_residual}
\end{equation}
The zero-sum residuals redistribute local credit without changing
the page total. Together with the page advantage $A_w$, they form the
policy signal defined next. Appendix~\ref{app:dual_conservation} proves
that the token advantages sum to the original page advantage.

\subsection{Credit-Aware Token Policy Refinement}
\label{subsec:hierarchical_policy_optimization}

Outcome-supervised GRPO assigns the same sequence advantage to
all tokens~\citep{shao2024deepseekmath}. Unconstrained local
corrections may also overturn the complete-page preference. We combine the
page advantage with zero-sum token residuals to refine local SID decisions
while preserving the page advantage.

Specifically, the advantage for each SID decision is
\begin{equation}
    \widetilde A_{w,k,\ell}
    =
    \frac{A_w}{NL}
    +
    \delta_{w,k,\ell}.
    \label{eq:token_advantage}
\end{equation}
Equation~\eqref{eq:token_advantage} adds the same offset to each scaled credit
$\Delta_{w,k,\ell}/Z$. This shift is orthogonal to the hyperplane of
allocations summing to $A_w$, so the result is the unique Euclidean
projection onto that hyperplane. This preserves pairwise differences between scaled credits. A
token can therefore receive a positive advantage even when the
page advantage is negative.

With these token advantages, we refine the policy on candidate pages
constructed by the same frozen decoder $\pi_{\mathrm{old}}$. Let
$h_{w,k,\ell}$ denote the autoregressive prefix preceding token
$y_{w,k,\ell}$. The ratio of its probabilities under the updated
and frozen policies at this prefix is
\begin{equation}
    \rho_{w,k,\ell}
    =
    \frac{
        \pi_\theta(y_{w,k,\ell}\mid h_{w,k,\ell})
    }{
        \pi_{\mathrm{old}}(y_{w,k,\ell}\mid h_{w,k,\ell})
    }.
    \label{eq:token_probability_ratio}
\end{equation}
The actor uses token-level decoder ratios on fixed candidate pages.
With clipping radius $\epsilon_{\mathrm{clip}}>0$, let $\widehat{\mathbb E}$
denote the empirical average over all valid SID decisions in the fixed
candidate set. We use the following PPO-style clipped,
credit-weighted refinement loss~\citep{schulman2017ppo}:
\begin{equation}
\begin{aligned}
    \mathcal L_{\mathrm{clip}}
    =
    -\widehat{\mathbb E}
    \Big[
        \min\big(
        &\rho_{w,k,\ell}\widetilde A_{w,k,\ell},
        \\
        &\operatorname{clip}
        \bigl(
            \rho_{w,k,\ell},
            1-\epsilon_{\mathrm{clip}},
            1+\epsilon_{\mathrm{clip}}
        \bigr)
        \widetilde A_{w,k,\ell}
        \big)
    \Big].
    \label{eq:policy_refinement}
\end{aligned}
\end{equation}
Clipping limits the effect of large probability ratios.
Appendix~\ref{app:policy_signal_decomposition} analyzes the update
at the frozen reference policy.

To further constrain policy drift, let $\mathcal L_{\mathrm{KL}}$ denote the
forward KL from $\pi_{\mathrm{old}}$ to $\pi_\theta$ over full decoder
distributions at the collected SID prefixes. With coefficient
$\lambda_{\mathrm{KL}}\geq0$, the final actor loss is
\begin{equation}
    \mathcal L_{\mathrm{actor}}
    =
    \mathcal L_{\mathrm{clip}}
    +
    \lambda_{\mathrm{KL}}\mathcal L_{\mathrm{KL}}.
    \label{eq:policy_objective}
\end{equation}
Critic-derived quantities are stop-gradient targets. After optimization,
EMA refreshes the rollout policy parameters $\theta_{\mathrm{roll}}$ for
the next round. Algorithm~\ref{alg:s2tpo} summarizes the procedure.

\begin{algorithm}[!t]
\caption{\textsc{S2T-PO} Post-Training}
\label{alg:s2tpo}
\footnotesize
\begin{algorithmic}[1]
\Require Initial policy $\pi_0$; logged sessions $\mathcal D_{\mathrm{log}}$; fixed SID mapping; environment $\mathcal E$.
\Require Group size $W$; number of critics $C$; coefficients $\beta$, $\epsilon_{\mathrm{clip}}$, $\lambda_{\mathrm{KL}}$, and $\eta_{\mathrm{EMA}}$.
\State Initialize $\pi_\theta\leftarrow\pi_0$, $\pi_{\mathrm{roll}}\leftarrow\pi_0$, and the session buffer with $\mathcal D_{\mathrm{log}}$.
\For{each post-training round}
    \State Roll out $\pi_{\mathrm{roll}}$ in $\mathcal E$ and append complete sessions to the buffer.
    \State Construct $\mathcal D_Q$ and return targets $R_t$ using Equation~\eqref{eq:session_return}.
    \State Train $\{Q_c\}_{c=1}^{C}$ using Equation~\eqref{eq:app_complete_critic_objective}.
    \State Freeze $\pi_{\mathrm{old}}\leftarrow\pi_{\mathrm{roll}}$ for candidate generation and token ratios.
    \For{each sampled context $X$}
        \State Decode valid item proposals under $\pi_{\mathrm{old}}$ using the SID trie.
        \State Assemble $W$ distinct complete pages with SID tensors $\{\mathbf Y_w\}_{w=1}^{W}$.
        \State Evaluate $q_w$ and compute $A_w$ by Equations~\eqref{eq:complete_page_value}--\eqref{eq:page_group_advantage}.
        \For{each page $w$ and item $k=1,\ldots,N$}
            \State Construct $\{\mathbf Y_{w,k}^{(\ell)}\}_{\ell=0}^{L}$ by Equation~\eqref{eq:app_partial_page_tensor}.
            \State Evaluate $q_{w,k,\ell}$ and compute credits by Equation~\eqref{eq:credit_assignment}.
        \EndFor
    \EndFor
    \State Compute $Z$, $\delta_{w,k,\ell}$, and $\widetilde A_{w,k,\ell}$ via \eqref{eq:app_credit_scale}, \eqref{eq:hierarchical_residual}, and \eqref{eq:token_advantage}, respectively.
    \State Update $\pi_\theta$ by minimizing Equation~\eqref{eq:policy_objective}.
    \State Update $\theta_{\mathrm{roll}}\leftarrow\eta_{\mathrm{EMA}}\theta_{\mathrm{roll}}+(1-\eta_{\mathrm{EMA}})\theta$.
\EndFor
\State \Return $\pi_\theta$ and $\pi_{\mathrm{roll}}$.
\end{algorithmic}
\end{algorithm}

\textbf{Computational complexity.} For $B_{\mathrm{ctx}}$ contexts, we
run one trie-constrained beam search per context and draw $W$ candidate
pages from its proposal pool. The $N$ item paths on each page share their
complete endpoint, so the $C$ critics evaluate $NL+1$ states per page.
Attribution costs $\mathcal O(B_{\mathrm{ctx}}CW(NL+1)\mathcal T_Q)$, where
$\mathcal T_Q$ is the cost of one critic forward pass.

\begin{samepage}
The states can be
evaluated in batches. Critic fitting scales linearly with the number of
training pages and critics, and teacher-forced actor updates process
$B_{\mathrm{ctx}}WN$ item sequences per epoch. At serving time, the updated TIGER
policy uses the same trie and decoding procedure as the base model.
\par
\end{samepage}

\section{Experiments}
\label{sec:experiments}

We evaluate \method under interactive, whole-session recommendation and
address the following research questions:
\begin{itemize}[leftmargin=*, itemsep=0pt, topsep=2pt, parsep=0pt, partopsep=0pt]
    \item \textbf{RQ1:} How does \method compare with sequential recommenders,
    interactive RL baselines, and SID-based post-training methods?
    \item \textbf{RQ2:} How sensitive is \method to its main hyperparameters?
    \item \textbf{RQ3:} How much does each component contribute to session outcomes across the five benchmark settings?
    \item \textbf{RQ4:} Can \method improve Advertiser Value in production?
\end{itemize}

\subsection{Datasets and Evaluation Protocols}
\label{sec:setup}

We evaluate on five public settings spanning short-video, movie, and
e-commerce recommendation. KuaiRand-Pure, KuaiRand-1K, and
KuaiRand-27K~\citep{kuairand} are evaluated in KuaiSim~\citep{kuaisim},
covering different catalog sizes and interaction densities. MovieLens-1M~\citep{harper2015movielens} and Amazon
Beauty~\citep{hou2024bridging} use an Agent4Rec-style interactive environment~\citep{zhang2023agent4rec}.
Table~\ref{tab:dataset_summary} distinguishes the source and action
catalogs. KuaiRand-1K has the largest evaluation catalog (4.37M items),
while KuaiRand-27K has the largest source catalog.

\begin{table}[t]
\centering
\caption{Summary statistics of the five benchmark datasets.}
\label{tab:dataset_summary}
\scriptsize
\setlength{\tabcolsep}{2.2pt}
\renewcommand{\arraystretch}{1.08}
\resizebox{\columnwidth}{!}{
\begin{tabular}{lrrrrr}
\toprule
Statistic & KR-Pure & KR-1K & KR-27K & ML-1M & Beauty \\
\midrule
\#Users
& 19,574 & 1,000 & 27,285 & 6,040 & 253 \\
\#Items (raw)
& 5,659 & 4,369,953 & 32,038,693 & 3,706 & 356 \\
\#Items (action)
& 5,659 & 4,369,953 & 1,213,841 & 3,292 & 356 \\
\#Interactions
& 1,341,250 & 11,713,045 & 322,278,385 & 1,000,209 & 2,123 \\
\#Sessions
& 303,472 & 29,600 & 814,169 & 22,814 & 1,558 \\
Avg. int./user
& 68.52 & 11,713.05 & 11,811.56 & 165.60 & 8.39 \\
Avg. int./session
& 4.42 & 395.71 & 395.84 & 43.84 & 1.36 \\
Avg. active days/user
& 15.50 & 29.60 & 29.84 & 3.78 & 6.16 \\
Density
& 0.012109 & 0.002680 & 0.000369 & 0.044684 & 0.023637 \\
\bottomrule
\end{tabular}
}
\vspace{2pt}
\parbox{\columnwidth}{
\scriptsize
\textbf{Note.} KR denotes KuaiRand and ML denotes MovieLens. A KuaiRand
session corresponds to one user-day. Raw items count the source catalog;
action items are the deterministic catalog exposed to all compared
policies after shared preprocessing.
}
\end{table}

In KuaiSim, each interaction serves one page and updates the simulated
session until user exit or the maximum horizon; accumulated whole-session
reward is the primary target. Agent4Rec instantiates users from historical
interactions and updates their states after each page, so current
recommendations affect later clicks, likes, and exit behavior. All methods
share the interaction budget, state-update protocol, and termination rules.

For KuaiSim, we report \textbf{Total Reward} (primary), \textbf{Depth},
\textbf{Avg Reward}, \textbf{Coverage}, and impression-level \textbf{Click}
and \textbf{Long View}. Total Reward is the undiscounted session return;
Depth measures session persistence, Avg Reward divides Total Reward by
Depth, and Coverage captures within-step exposure diversity. Click reflects
immediate response, whereas Long View indicates stronger engagement. For
Agent4Rec, \textbf{Recall} and \textbf{Precision} measure relevance,
\textbf{Click} and \textbf{Likes} record positive feedback, and
\textbf{Exit Page} measures session persistence. Together, these metrics
reveal whether gains arise from longer sessions, stronger responses, better
relevance, or broader exposure rather than one aggregate score. Critics use
discounted returns for training, while evaluation reports undiscounted Total
Reward for cross-method comparability.

\subsection{Implementation Details}
\label{sec:implementation}

All SID-based methods use TIGER~\citep{rajput2024tiger} as the base
generator and four SID levels. The per-level codebook size is $B=32$ for
KR-Pure, MovieLens, and Beauty, and $B=128$ for KR-1K and KR-27K. Within
each dataset, they share the SID mapping, next-token-imitation checkpoint,
backbone, and decoding configuration. Unless stated otherwise, each page
contains $N=6$ items, the maximum history length is $50$, the session
horizon is $20$, and we set the beam width to $16$ during trie-constrained decoding.

\method uses $C=8$ page critics and groups of $W=8$ complete candidates.
All methods use the fixed evaluation seeds $2024$, $2025$, and $2026$.
Each KuaiSim result averages $200$ episodes per seed, or $600$ episodes in
total. For Agent4Rec, we use \texttt{gpt-5.4} with temperature $0$; the same
seeds control user-profile and session sampling, while all methods share the
profiles, prompts, page budget, and termination rules. All offline experiments
were run on two NVIDIA L20 GPUs with $48$ GB memory each.
Appendix~\ref{app:training_diagnostics} details the critic objective.

\subsection{Baselines}
\label{sec:baselines}

We compare \method with three baseline families and include random
recommendation as a lower bound.
\begin{itemize}[leftmargin=*, itemsep=0pt, topsep=2pt, parsep=0pt, partopsep=0pt]
    \item \textbf{Sequential recommenders:}
    GRU4Rec~\citep{hidasi2016gru4rec}, SASRec~\citep{kang2018sasrec}, and
    BERT4Rec~\citep{sun2019bert4rec}, which rank items by interaction history.

    \item \textbf{Interactive RL:}
    DDPG~\citep{lillicrap2015ddpg}, A2C~\citep{mnih2016async},
    TD3~\citep{fujimoto2018td3}, and HAC~\citep{levy2019hac}, which optimize
    long-term returns under matched budgets.

    \item \textbf{SID-based generative methods:}
    TIGER-base~\citep{rajput2024tiger} trained by next-token imitation, and
    its post-trained variants T+DPO~\citep{rafailov2023dpo},
    T+S-DPO~\citep{sdpo}, T+GRPO~\citep{shao2024deepseekmath}, and
    T+SPRec~\citep{sprec}. These methods apply sequence-level preference,
    group-relative, or self-play objectives to the same base generator.
\end{itemize}
SID post-training methods share the same base generator.
We evaluate a joint-page policy-gradient baseline under stochastic SID
sampling on KuaiRand-Pure in Appendix~\ref{app:discrete_page_pg}.

\begin{table*}[t]
\centering
\caption{Unified evaluation results on KuaiSim and Agent4Rec. T denotes
TIGER. Values are rounded to two decimals. Bold and underline mark the best
and second-best unrounded values; gains in parentheses are computed before
rounding.}
\label{tab:main_results}
\tiny
\setlength{\tabcolsep}{2.2pt}
\renewcommand{\arraystretch}{0.88}
\newcommand{\gainpct}[1]{\,{\scriptsize(#1\%)}}
\resizebox{\textwidth}{!}{
\begin{tabular}{lll*{14}{c}}
\toprule
\multicolumn{1}{c}{\multirow{2}{*}{\scriptsize\textbf{Platform}}}
& \multicolumn{1}{c}{\multirow{2}{*}{\scriptsize\textbf{Dataset}}}
& \multicolumn{1}{c}{\multirow{2}{*}{\scriptsize\textbf{Metric}}}
& \multicolumn{1}{c}{}
& \multicolumn{3}{c}{Sequential Recommendation}
& \multicolumn{4}{c}{Interactive RL}
& \multicolumn{6}{c}{SID-based Generative} \\
\cmidrule(lr){5-7}
\cmidrule(lr){8-11}
\cmidrule(lr){12-17}
& &
& Random & GRU4Rec & SASRec & BERT4Rec
& DDPG & A2C & TD3 & HAC
& T-base & T+DPO & T+S-DPO & T+GRPO & T+SPRec & Ours \\
\midrule

\multirow{18}{*}{KuaiSim}
& \multirow{6}{*}{KuaiRand-Pure}
& Total Reward
& 1.50 & 1.97 & 4.36 & 4.70
& 2.39 & 4.48 & 4.65 & 4.86
& 4.79 & 5.03 & 5.09 & \underline{5.13} & 5.11 & \textbf{5.26}\gainpct{+2.38} \\
&& Depth
& 10.72 & 10.94 & 12.10 & 12.26
& 11.13 & 12.20 & 12.26 & 12.33
& 12.31 & 12.41 & 12.44 & \underline{12.47} & 12.45 & \textbf{12.56}\gainpct{+0.72} \\
&& Avg Reward
& 0.14 & 0.18 & 0.36 & 0.38
& 0.21 & 0.37 & 0.38 & 0.39
& 0.39 & 0.41 & 0.41 & \underline{0.41} & 0.41 & \textbf{0.42}\gainpct{+1.68} \\
&& Coverage
& \textbf{0.98} & \underline{0.94} & 0.30 & 0.82
& 0.06 & 0.09 & 0.06 & 0.07
& 0.74 & 0.71 & 0.77 & 0.75 & 0.73 & 0.79 \\
&& Click \%
& 13.95 & 18.02 & 35.81 & 38.31
& 21.45 & 36.84 & 37.84 & 39.22
& 38.65 & 40.64 & 41.06 & \underline{41.49} & 41.29 & \textbf{42.51}\gainpct{+2.46} \\
&& Long View \%
& 8.71 & 13.04 & 31.09 & 33.18
& 16.48 & 29.73 & 30.53 & 32.85
& 32.54 & 34.13 & 34.56 & \underline{34.78} & 34.61 & \textbf{35.68}\gainpct{+2.59} \\

\cmidrule(lr){2-17}
& \multirow{6}{*}{KuaiRand-1K}
& Total Reward
& 2.83 & 4.67 & 4.62 & 5.37
& 6.35 & 6.53 & 6.72 & 6.89
& 6.75 & 7.05 & 7.13 & \underline{7.21} & 7.18 & \textbf{7.42}\gainpct{+2.82} \\
&& Depth
& 11.36 & 12.27 & 12.24 & 12.60
& 13.08 & 13.20 & 13.28 & 13.35
& 13.30 & 13.42 & 13.46 & \underline{13.50} & 13.48 & \textbf{13.60}\gainpct{+0.74} \\
&& Avg Reward
& 0.25 & 0.38 & 0.38 & 0.43
& 0.49 & 0.49 & 0.51 & 0.52
& 0.51 & 0.53 & 0.53 & \underline{0.53} & 0.53 & \textbf{0.55}\gainpct{+2.06} \\
&& Coverage
& \textbf{1.00} & \underline{0.95} & 0.88 & 0.88
& 0.17 & 0.33 & 0.30 & 0.26
& 0.71 & 0.69 & 0.74 & 0.72 & 0.70 & 0.75 \\
&& Click \%
& 27.44 & 40.36 & 39.84 & 45.44
& 51.38 & 52.15 & 53.16 & 54.24
& 53.11 & 55.28 & 55.84 & \underline{56.17} & 56.00 & \textbf{57.13}\gainpct{+1.70} \\
&& Long View \%
& 22.80 & 37.59 & 37.40 & 41.98
& 48.93 & 49.79 & 51.17 & 52.30
& 51.33 & 52.86 & 53.37 & \underline{53.82} & 53.61 & \textbf{55.02}\gainpct{+2.23} \\

\cmidrule(lr){2-17}
& \multirow{6}{*}{KuaiRand-27K}
& Total Reward
& 2.88 & 4.74 & 4.91 & 5.32
& 5.51 & 5.24 & 5.68 & 5.83
& 5.97 & 6.22 & \underline{6.31} & 6.28 & 6.24 & \textbf{6.55}\gainpct{+3.94} \\
&& Depth
& 11.38 & 12.31 & 12.39 & 12.61
& 12.71 & 12.58 & 12.80 & 12.87
& 12.93 & 13.06 & \underline{13.08} & \underline{13.08} & 13.06 & \textbf{13.22}\gainpct{+1.07} \\
&& Avg Reward
& 0.25 & 0.38 & 0.40 & 0.42
& 0.43 & 0.42 & 0.44 & 0.45
& 0.46 & 0.48 & \underline{0.48} & 0.48 & 0.48 & \textbf{0.50}\gainpct{+2.93} \\
&& Coverage
& \textbf{1.00} & 0.85 & 0.79 & \underline{1.00}
& 0.25 & 0.42 & 0.31 & 0.28
& 0.89 & 0.86 & 0.91 & 0.88 & 0.87 & 0.91 \\
&& Click \%
& 27.90 & 41.10 & 41.85 & 44.72
& 45.22 & 43.39 & 45.94 & 46.78
& 46.15 & 47.59 & \underline{48.16} & 48.08 & 47.74 & \textbf{50.52}\gainpct{+4.90} \\
&& Long View \%
& 23.26 & 37.73 & 38.60 & 41.92
& 40.18 & 38.84 & 41.02 & 41.74
& 41.10 & 42.78 & \underline{42.87} & 42.82 & 42.61 & \textbf{45.21}\gainpct{+5.48} \\

\midrule

\multirow{10}{*}{Agent4Rec}
& \multirow{5}{*}{MovieLens}
& Recall
& 0.50 & 0.61 & 0.67 & 0.69
& 0.75 & 0.68 & 0.75 & \underline{0.75}
& 0.64 & 0.70 & 0.71 & 0.73 & 0.72 & \textbf{0.76}\gainpct{+1.81} \\
&& Precision
& 0.13 & \underline{0.24} & \textbf{0.25} & 0.23
& 0.21 & 0.20 & 0.20 & 0.20
& 0.21 & 0.21 & 0.22 & 0.21 & 0.21 & 0.22 \\
&& Click
& 0.39 & 0.53 & 0.60 & 0.63
& 0.76 & 0.76 & \underline{0.77} & 0.74
& 0.55 & 0.69 & 0.70 & 0.73 & 0.72 & \textbf{0.79}\gainpct{+3.39} \\
&& Exit Page
& 9.72 & 11.96 & 13.44 & 13.88
& 16.04 & 16.10 & \underline{16.18} & 15.70
& 12.80 & 14.92 & 15.18 & 15.62 & 15.48 & \textbf{16.74}\gainpct{+3.46} \\
&& Likes
& 0.60 & 0.76 & 0.76 & 0.78
& \underline{0.91} & 0.90 & 0.90 & 0.90
& 0.76 & 0.84 & 0.85 & 0.87 & 0.86 & \textbf{0.92}\gainpct{+1.68} \\

\cmidrule(lr){2-17}
& \multirow{5}{*}{Beauty}
& Recall
& 0.47 & 0.60 & 0.63 & 0.65
& \underline{0.72} & 0.68 & 0.72 & 0.71
& 0.65 & 0.68 & 0.69 & 0.70 & 0.69 & \textbf{0.73}\gainpct{+2.12} \\
&& Precision
& 0.12 & 0.22 & \textbf{0.23} & \underline{0.22}
& 0.20 & 0.19 & 0.19 & 0.19
& 0.20 & 0.20 & 0.21 & 0.20 & 0.20 & 0.21 \\
&& Click
& 0.38 & 0.55 & 0.57 & 0.59
& 0.70 & 0.69 & 0.72 & \underline{0.73}
& 0.57 & 0.64 & 0.66 & 0.67 & 0.67 & \textbf{0.74}\gainpct{+1.92} \\
&& Exit Page
& 9.66 & 12.08 & 12.62 & 13.16
& 14.88 & 14.73 & 15.09 & \underline{15.36}
& 12.94 & 13.93 & 14.08 & 14.52 & 14.40 & \textbf{15.62}\gainpct{+1.69} \\
&& Likes
& 0.58 & 0.74 & 0.73 & 0.76
& \underline{0.89} & 0.86 & 0.89 & 0.88
& 0.75 & 0.82 & 0.83 & 0.85 & 0.84 & \textbf{0.91}\gainpct{+1.81} \\

\bottomrule
\end{tabular}
}
\end{table*}

\subsection{Overall Performance (RQ1)}
\label{sec:overall}

Table~\ref{tab:main_results} compares S2T-PO with sequential recommenders,
interactive RL methods, and SID-based post-training baselines across five
benchmark settings. On KuaiRand-Pure, KuaiRand-1K, and KuaiRand-27K,
S2T-PO improves Total Reward by 2.38\%, 2.82\%, and 3.94\% over the
strongest baseline for each setting, respectively. The closest competitors
are T+GRPO on the first two datasets and T+S-DPO on the third. All three
comparisons use the same TIGER backbone and SID mapping. Relative to
TIGER-base, the gains range from 9.67\% to 9.92\%.
HAC achieves the highest Total Reward among the interactive RL
baselines. S2T-PO outperforms HAC by about 0.40, 0.53, and 0.72
on the three KuaiRand datasets, respectively.

The higher session returns accompany improvements in both session depth and
reward per page. Across the three KuaiRand settings, Depth increases by
0.72\%--1.07\% and Avg Reward by 1.68\%--2.93\% over the strongest
baseline for each metric. On KuaiRand-27K, the Long View rate also rises
from 42.87\% to 45.21\%, indicating stronger engagement on individual impressions.

S2T-PO combines these reward gains with Coverage of 0.79, 0.75, and 0.91
across the three KuaiRand settings. The corresponding best Coverage values
among interactive RL baselines are 0.09, 0.33, and 0.42. On KuaiRand-27K,
S2T-PO and T+S-DPO both report Coverage of 0.91 at the precision shown in
Table~\ref{tab:main_results}, while S2T-PO achieves higher Total Reward.

The gains in session persistence also appear in Agent4Rec. On MovieLens and
Beauty, S2T-PO increases Exit Page from 16.18 to 16.74 and from 15.36 to
15.62, respectively, relative to the strongest baseline on that metric.
It also leads on Recall, Click, and Likes in both settings. SASRec achieves
the highest Precision, while S2T-PO leads on the measures of positive
feedback and session persistence.
Among methods sharing the TIGER backbone, T+GRPO is the closest baseline
on Exit Page. S2T-PO exceeds it by roughly one page on both MovieLens
and Beauty.

\subsection{Hyperparameter Sensitivity (RQ2)}
\label{sec:hparam}

\begin{figure}[!t]
    \centering
    \captionsetup[subfigure]{font=scriptsize,skip=1pt}

    \begin{subfigure}{0.485\linewidth}
        \centering
        \includegraphics[width=\linewidth]{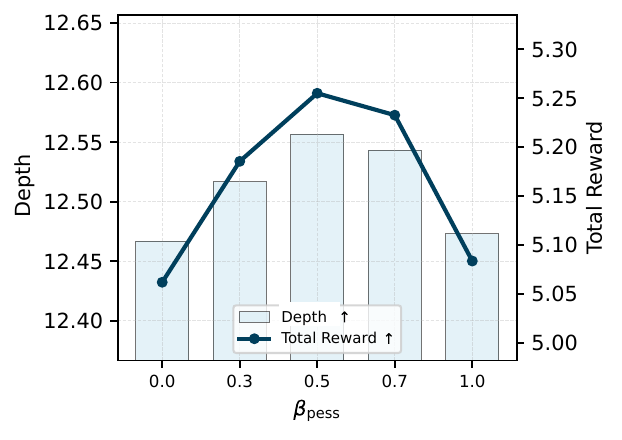}
        \caption{$\beta$}
    \end{subfigure}
    \hfill
    \begin{subfigure}{0.485\linewidth}
        \centering
        \includegraphics[width=\linewidth]{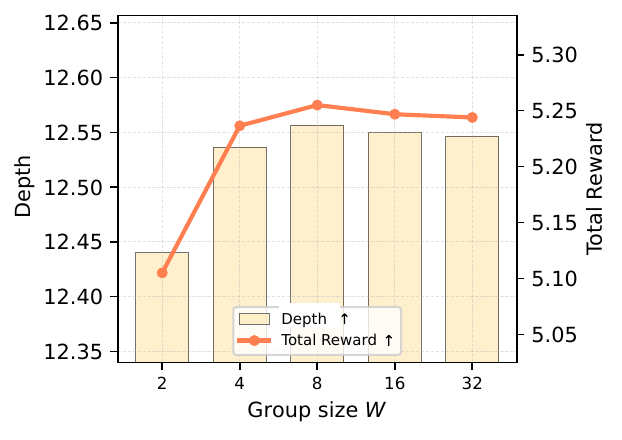}
        \caption{$W$}
    \end{subfigure}

    \begin{subfigure}{0.485\linewidth}
        \centering
        \includegraphics[width=\linewidth]{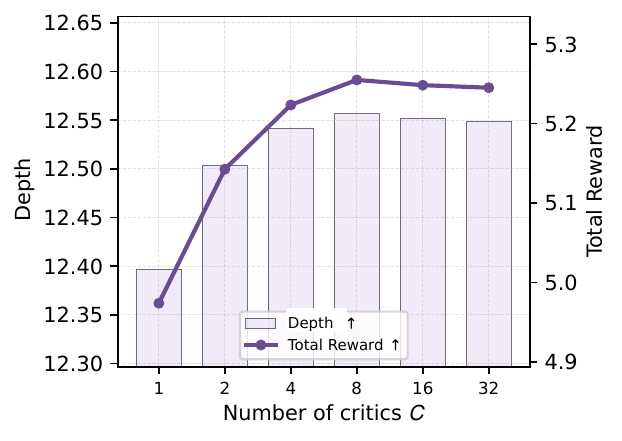}
        \caption{$C$}
    \end{subfigure}
    \hfill
    \begin{subfigure}{0.485\linewidth}
        \centering
        \includegraphics[width=\linewidth]{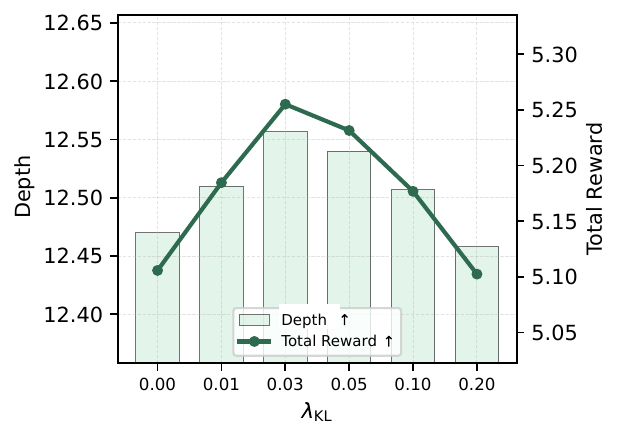}
        \caption{$\lambda_{\mathrm{KL}}$}
    \end{subfigure}

    \begin{subfigure}{0.485\linewidth}
        \centering
        \includegraphics[width=\linewidth]{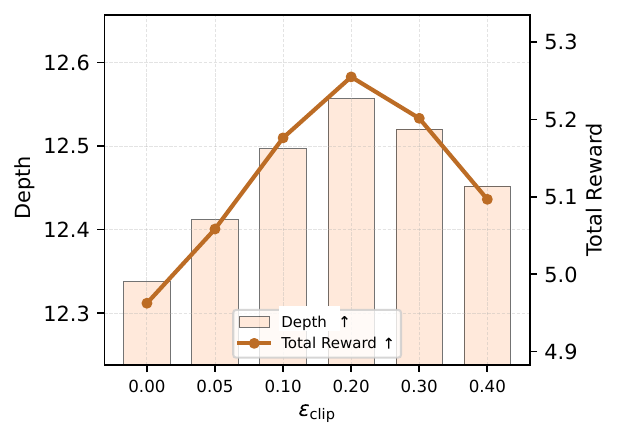}
        \caption{$\epsilon_{\mathrm{clip}}$}
    \end{subfigure}
    \hfill
    \begin{subfigure}{0.485\linewidth}
        \centering
        \includegraphics[width=\linewidth]{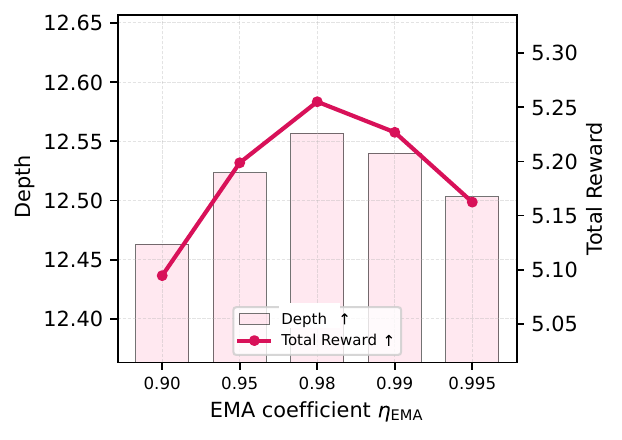}
        \caption{$\eta_{\mathrm{EMA}}$}
    \end{subfigure}

    \caption{Sensitivity on KuaiRand-Pure. Bars show Depth and lines show Total Reward.}
    \Description{Six panels show one sweep each, ordered by row: disagreement penalty and candidate group size, critic count and KL weight, then clip threshold and EMA coefficient. Returns level off at larger group sizes and critic counts, and the other four sweeps reach their highest returns at interior settings.}
    \label{fig:hparam_sensitivity}
\end{figure}

Figure~\ref{fig:hparam_sensitivity} shows how Total Reward and Depth
change on KuaiRand-Pure as we vary one hyperparameter at a time.

For page-value estimation, Total Reward peaks at $\beta=0.5$ among the
values tested (Figure~\ref{fig:hparam_sensitivity}(a)). A nonzero penalty
discounts pages with high critic disagreement. Return falls again at the
strongest penalty tested. Increasing the critic ensemble from one to eight
improves return, with little change beyond eight
(Figure~\ref{fig:hparam_sensitivity}(c)). A single critic supplies a point
estimate, and the single-critic ablation in Table~\ref{tab:ablation} likewise
yields lower return.

For group-relative updates, most of the gain comes from increasing the
candidate group from two to eight pages (Figure~\ref{fig:hparam_sensitivity}(b)).
A larger group broadens the set of pages used to estimate relative
advantages within each context. The curve changes little at 16 and 32 pages.
Each additional page requires critic evaluations along the SID paths of
its items. The plateau at larger groups favors eight candidates under
this evaluation protocol.

For policy updates, Total Reward peaks at $\lambda_{\mathrm{KL}}=0.03$,
$\epsilon_{\mathrm{clip}}=0.20$, and $\eta_{\mathrm{EMA}}=0.98$ in the
respective sweeps (Figure~\ref{fig:hparam_sensitivity}(d--f)). KL regularization
anchors the learner to the reference policy, clipping moderates the effect
of large token-ratio changes, and EMA controls how quickly the rollout
policy follows the learner. Total Reward and Depth generally move together
across the sweeps.
KL compares full decoder distributions on the same prefixes used to
compute collected token ratios. Increasing $\eta_{\mathrm{EMA}}$ slows the
rollout policy's response to changes in the learner.

\subsection{Component Analysis (RQ3)}
\label{sec:ablation}

Table~\ref{tab:ablation} groups six ablations by value estimation,
policy updating, and pathwise attribution. Each module contributes across
all five datasets and both environments.

\begin{table*}[t]
\centering
\caption{Component analysis on five datasets. Total R. and Depth are reported for KuaiSim; Click and Exit Page for Agent4Rec.}
\label{tab:ablation}
\scriptsize
\setlength{\tabcolsep}{3.6pt}
\renewcommand{\arraystretch}{0.92}
\resizebox{\textwidth}{!}{
\begin{tabular}{llcccccccccc}
\toprule
\multirow{2}{*}{Module}
& \multirow{2}{*}{Variant}
& \multicolumn{2}{c}{KuaiRand-Pure}
& \multicolumn{2}{c}{KuaiRand-1K}
& \multicolumn{2}{c}{KuaiRand-27K}
& \multicolumn{2}{c}{MovieLens}
& \multicolumn{2}{c}{Beauty} \\
\cmidrule(lr){3-4}
\cmidrule(lr){5-6}
\cmidrule(lr){7-8}
\cmidrule(lr){9-10}
\cmidrule(lr){11-12}
&
& Total R. & Depth
& Total R. & Depth
& Total R. & Depth
& Click & Exit Page
& Click & Exit Page \\
\midrule

\multicolumn{2}{l}{\method full}
& \textbf{5.26} & \textbf{12.56}
& \textbf{7.42} & \textbf{13.60}
& \textbf{6.55} & \textbf{13.22}
& \textbf{0.79} & \textbf{16.74}
& \textbf{0.74} & \textbf{15.62} \\

\midrule
\multirow{2}{*}{\begin{tabular}[c]{@{}l@{}}Value\\estimation\end{tabular}}
& w/o critic ensemble
& 4.97 & 12.40
& 7.01 & 13.42
& 6.19 & 13.06
& 0.76 & 16.20
& 0.71 & 15.15 \\
& w/o uncertainty penalty
& 5.06 & 12.47
& 7.15 & 13.48
& 6.31 & 13.10
& 0.77 & 16.34
& 0.72 & 15.30 \\

\addlinespace[1pt]
\midrule
\multirow{2}{*}{\begin{tabular}[c]{@{}l@{}}Update\\objective\end{tabular}}
& w/o group-relative adv.
& 5.04 & 12.44
& 7.13 & 13.46
& 6.26 & 13.07
& 0.76 & 16.24
& 0.72 & 15.22 \\
& w/o KL regularization
& 5.11 & 12.47
& 7.19 & 13.49
& 6.34 & 13.11
& 0.77 & 16.32
& 0.72 & 15.31 \\

\addlinespace[1pt]
\midrule
\multirow{2}{*}{\begin{tabular}[c]{@{}l@{}}Pathwise\\attribution\end{tabular}}
& w/o token attribution
& 5.11 & 12.49
& 7.24 & 13.51
& 6.38 & 13.12
& 0.77 & 16.42
& 0.73 & 15.38 \\
& w/o item \& token attribution
& 4.98 & 12.41
& 7.08 & 13.43
& 6.24 & 13.06
& 0.75 & 16.12
& 0.71 & 15.12 \\

\bottomrule
\end{tabular}
}
\end{table*}

\textbf{Value estimation.} Replacing the ensemble with one critic removes
both averaging and uncertainty estimation and causes the larger drop.
Removing only the uncertainty penalty also reduces performance.
On KuaiRand-27K, Total Reward falls from 6.55 to 6.31 without the
uncertainty penalty and to 6.19 when we use one critic in place of the full ensemble.

\textbf{Critic supervision.} Table~\ref{tab:critic_objective_ablation}
compares critic training objectives on held-out value estimation and
downstream policy performance. Compared with page-only regression, the full
objective reduces item MAE from 0.221 to 0.136 and prefix MAE from 0.109 to
0.066, while raising pairwise item ordering accuracy from 58.4\% to 70.4\%.
Among the single-term ablations, removing the ranking loss causes the largest
drop in ordering accuracy, to 64.2\%. On KuaiRand-Pure, the full objective
raises Total Reward from 5.1211 to 5.2550, a gain of 2.61\% over
page-only supervision.

\begin{table}[!t]
\centering
\caption{Effect of critic supervision on held-out value estimates and
KuaiRand-Pure Total Reward. Pair Acc. measures pairwise item ordering accuracy.}
\label{tab:critic_objective_ablation}
\footnotesize
\setlength{\tabcolsep}{2pt}
\begin{tabular*}{\columnwidth}{@{\extracolsep{\fill}}lcccc@{}}
\toprule
Variant & Item MAE $\downarrow$ & Prefix MAE $\downarrow$
& Pair Acc. $\uparrow$ & Total Reward $\uparrow$ \\
\midrule
Page-only & 0.221 & 0.109 & 0.584 & 5.1211 \\
w/o item & 0.174 & 0.073 & 0.691 & 5.1852 \\
w/o prefix & 0.143 & 0.096 & 0.697 & 5.1922 \\
w/o ranking & 0.141 & 0.069 & 0.642 & 5.2229 \\
Full critic & \textbf{0.136} & \textbf{0.066} & \textbf{0.704} & \textbf{5.2550} \\
\bottomrule
\end{tabular*}
\end{table}

\begin{figure}[!t]
    \centering
    \captionsetup[subfigure]{font=scriptsize,skip=1pt}
    \includegraphics[page=1,width=\linewidth]{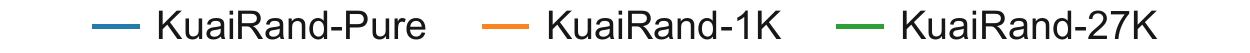}\par
    \begin{subfigure}[t]{0.48\linewidth}
        \centering
        \includegraphics[page=2,width=\linewidth]{critic_diagnostics_readable_labels.pdf}
        \caption{Page-level Q loss.}
        \label{fig:critic_page_q_loss}
    \end{subfigure}
    \hfill
    \begin{subfigure}[t]{0.48\linewidth}
        \centering
        \includegraphics[page=3,width=\linewidth]{critic_diagnostics_readable_labels.pdf}
        \caption{Q-value correlation.}
        \label{fig:critic_q_corr}
    \end{subfigure}

    \begin{subfigure}[t]{0.48\linewidth}
        \centering
        \includegraphics[page=4,width=\linewidth]{critic_diagnostics_readable_labels.pdf}
        \caption{Item residual MAE.}
        \label{fig:critic_item_residual_mae}
    \end{subfigure}
    \hfill
    \begin{subfigure}[t]{0.48\linewidth}
        \centering
        \includegraphics[page=5,width=\linewidth]{critic_diagnostics_readable_labels.pdf}
        \caption{Ensemble uncertainty.}
        \label{fig:critic_ensemble_std}
    \end{subfigure}

    \caption{Critic diagnostics on three KuaiRand datasets. Solid curves
    show smoothed trends.}
    \Description{Four line charts track critic diagnostics over training for KuaiRand-Pure, KuaiRand-1K, and KuaiRand-27K. Page Q loss and item residual error decrease and value correlation rises. The ensemble standard deviation remains above zero.}
    \label{fig:critic_attribution_diagnostics}
\end{figure}

\textbf{Critic diagnostics.} Figure~\ref{fig:critic_attribution_diagnostics}
tracks the critic ensemble during training on all three KuaiRand datasets.
Page-level Q loss decreases, and the correlation between predicted Q-values
and return targets increases (Figure~\ref{fig:critic_attribution_diagnostics}(a,b)).
Item residual MAE drops most rapidly early in training and then decreases
more gradually, with KuaiRand-Pure reaching the lowest error
(Figure~\ref{fig:critic_attribution_diagnostics}(c)). The average standard
deviation across critics stays above zero as the error falls
(Figure~\ref{fig:critic_attribution_diagnostics}(d)). S2T-PO uses this
disagreement to discount candidate pages whose long-term values the critics
disagree on.

\textbf{Policy updating.} Without group-relative advantage, updates depend
on absolute scores whose scales vary across contexts. Removing KL also
hurts: clipping limits individual ratio changes, but KL additionally
anchors repeated updates to the reference policy.

\textbf{Pathwise attribution.} Table~\ref{tab:ablation} separates two sources of
improvement. On KuaiRand-Pure, assigning credit to individual items
raises Total Reward from 4.98 to 5.11. Distinguishing tokens within
each item raises it further to 5.26. Compared with uniform token credit within
an item, pathwise attribution improves Total Reward by 0.18
on KuaiRand-1K and 0.17 on KuaiRand-27K.
The same pattern holds for session length. On MovieLens, Exit Page
rises from 16.12 without either level of attribution to 16.42 with
item credit alone and 16.74 with both levels. On Beauty, the
corresponding values are 15.12, 15.38, and 15.62.
These comparisons show that even after the policy distinguishes
items on a page, it benefits from learning which decisions along
each item's SID path to reinforce.

\textbf{Rollout validation.} With context, other items, and continuation
policy fixed, we use 64 session rollouts per legal item replacement
condition or SID prefix. Item-credit and return changes have Spearman
correlations of 0.61, 0.58, and 0.63 on KuaiRand-Pure, KuaiRand-1K,
and KuaiRand-27K, respectively. On KuaiRand-Pure, token credits correlate
with adjacent discounted prefix-value differences (Spearman 0.55,
95\% user-cluster bootstrap CI [0.40, 0.67]).

\subsection{Online Evaluation at Kuaishou (RQ4)}
\label{sec:online_deployment}

\begin{figure}[t]
    \centering
    \includegraphics[width=0.85\columnwidth]{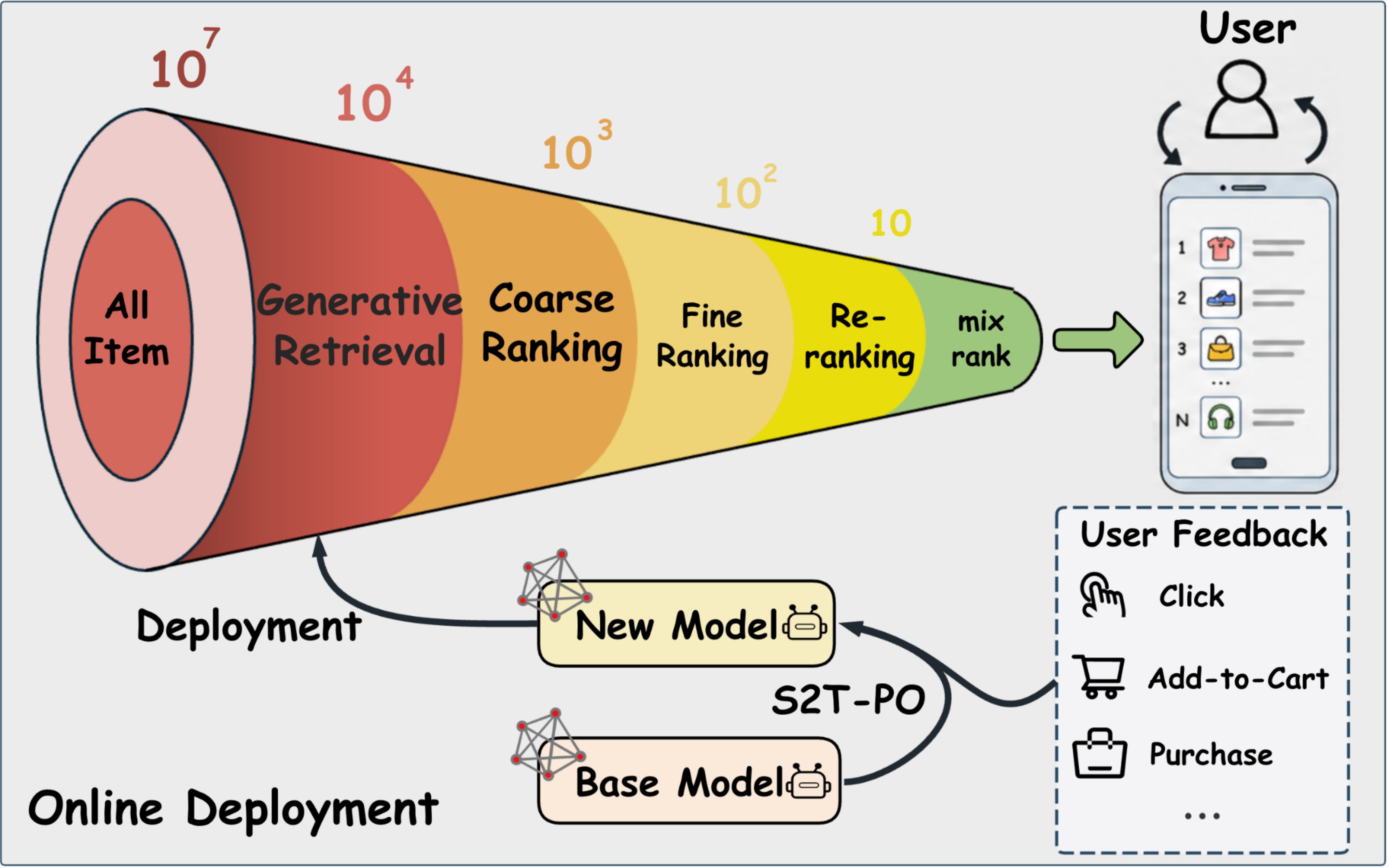}
    \caption{Production deployment of \method. The base and new models denote
    the GRPO-trained control and \method-trained treatment policies,
    respectively. Only the retrieval policy changes. Both policies pass their candidates to
    the same ranking and blending stages.}
    \Description{A funnel narrows the item catalog through generative retrieval, coarse ranking, fine ranking, reranking, and blending. The ranked items are shown on a phone. Feedback such as clicks, cart additions, and purchases feeds the post-training step that produces the new retrieval model.}
    \label{fig:production_deployment}
\end{figure}

Figure~\ref{fig:production_deployment} shows how \method fits into
Kuaishou's advertising pipeline. The post-trained policy replaces the
generative retrieval model and uses the existing decoding interface, ranking,
and blending stages. The deployed policy requires no critic calls or
additional credit computations at serving time.

Before full deployment, we run a seven-day A/B test following standard
practice~\citep{kohavi2012trustworthy}. We randomize at the device level,
allocate equal shares of traffic to the control and treatment arms, and keep
assignments fixed throughout the test. Each arm covers tens of millions of ad
impressions in mini-games and hundreds of thousands in the novel reader. The
control is the deployed
generative retrieval policy post-trained with a standard GRPO
objective~\citep{shao2024deepseekmath}, while the treatment starts from the
same policy checkpoint and is post-trained with \method. Both arms use
the same model backbone and serving pipeline. We use Exposure as a
volume guardrail, Cost as an immediate consumption metric, and Advertiser
Value (ADVV)---the amount the platform can reasonably charge for delivered
traffic---as the primary business metric.

\begin{table}[t]
\centering
\caption{Online uplift of \method over the GRPO-trained generative retrieval
baseline during the seven-day experiment.}
\label{tab:online_deployment}
\small
\setlength{\tabcolsep}{8pt}
\renewcommand{\arraystretch}{1.10}
\begin{tabular}{@{}lcc@{}}
\toprule
Metric & Mini-games & Novel reader \\
\midrule
Exposure uplift (\%)    & +0.65 & +0.83 \\
Cost uplift (\%)        & +0.54 & +0.62 \\
ADVV uplift (\%)        & +2.56 & +9.36 \\
\bottomrule
\end{tabular}
\end{table}

Table~\ref{tab:online_deployment} shows that Advertiser Value increased
by 2.56\% in mini-games and 9.36\% in the novel reader. Exposure and cost
each increased by less than 1\% in both settings. We estimate that Advertiser Value per impression rose by approximately
1.90\% in mini-games and 8.46\% in the novel reader. In September 2026, following
the seven-day A/B test, Kuaishou completed the rollout of S2T-PO
across multiple advertising scenarios.

\section{Related Work}
\label{sec:related_work}

\subsection{SID-Based Generative Recommendation}
Generative recommendation selects items through sequence generation.
Language-based systems use text, whereas generative retrieval decodes item
identifiers~\citep{geng2022p5,dsi,rajput2024tiger}. TIGER uses constrained
Semantic Identifiers (SIDs). OneRec unifies session-wise
generation~\citep{onerec}, while MiniOneRec provides open-source
scaling~\citep{minionerec}. SIDs avoid exhaustive scoring through valid
hierarchical decoding.

Other work improves identifier expressiveness. TDM introduces
hierarchical indexing, while LETTER,
ActionPiece, Pctx, and MTGRec enrich identifiers with semantic,
collaborative, contextual, personalized, or multi-code
structure~\citep{tdm,letter,actionpiece,pctx,mtgrec}. These designs enrich
identifiers but do not explain how delayed page value maps to internal
decisions. \method retains the SID generator and uses session
returns to supervise each decision along the decoding path of an item.

\subsection{Post-Training and Credit Assignment}
Post-training determines which generated pages the policy should prefer.
PPO performs clipped reward
optimization, DPO learns pairwise preferences, and GRPO compares sampled
outputs~\citep{schulman2017ppo,rafailov2023dpo,shao2024deepseekmath}.
Recommendation variants such as S-DPO, SPRec, OneRec, OneRec-V2, and ReRe
introduce multi-negative preferences, self-play, iterative
alignment, or interaction feedback~\citep{sdpo,sprec,onerec,onerecv2,rere}.
HRPO uses item feedback to estimate the utility of SID
prefixes~\citep{guo2026hrpo}. \method instead estimates how each prefix
changes the long-term value of the page. The same item can thus
receive different credit depending on the other recommendations
shown to the user.

Methods for sequence credit offer a partial solution. REINFORCE,
sequence training, actor--critic prediction, SeqGAN, and VinePPO
learn from trajectory
outcomes~\citep{williams1992simple,ranzato2016sequence,bahdanau2017actorcritic,seqgan,vineppo},
while attribution methods distribute collective rewards through
Shapley values, path attribution, difference rewards, or
counterfactual baselines~\citep{shapley1953value,sundararajan2017axiomatic,wolpert2001optimal,foerster2018counterfactual}.
In \method, each attribution path varies the prefix of
one item while holding all other items fixed. This ties each token's
credit to the same complete-page value used to compare candidate
pages for the current user.

\subsection{Long-Term Recommendation}
The need for hierarchical credit becomes more pronounced when current
recommendations affect future engagement. Long-term recommendation models
this sequential dependence~\citep{sutton2018rl,zou2019longterm}: prior work
applies reinforcement learning to item and list decisions~\citep{zhao2018listwise}.
SlateQ models the value of a slate as a weighted sum of item values under
assumptions on user choice and state transitions. This decomposition lets
the learner reuse item-value estimates across different
slates~\citep{christakopoulou2019slateq}.
Slate values are defined over completed items. Since a partial SID can
represent multiple candidates~\citep{rajput2024tiger}, the value of a completed item cannot identify
which prefix decisions contributed to the value of the slate.

An autoregressive SID sampler factors an ordered slate's probability
over legal token choices. The joint probability supports a page-level
policy-gradient update in which every token on the page shares
the same advantage~\citep{williams1992simple,shao2024deepseekmath}, regardless of its local contribution. Appendix~\ref{app:discrete_page_pg} compares
this update with token-level alternatives using the same sampled pages for all methods.

RecSim and KuaiSim support controlled session evaluation, and
KuaiRand provides randomized exposure data that reduces evaluation
bias~\citep{recsim,kuaisim,kuairand}. Together, these resources make
delayed outcomes and future effects observable.

Learning from logs or simulators nevertheless remains vulnerable to
extrapolation error. Offline and model-based RL therefore constrain
updates or penalize uncertain values~\citep{fujimoto2019bcq,kumar2020cql,yu2020mopo}.
\method discounts pages when the critics disagree and uses the same
conservative estimates to assign credit to individual SID decisions.

\section{Conclusion}
\label{sec:conclusion}

We presented S2T-PO, a post-training framework that uses whole-session
feedback to improve the token-level decisions of a generative recommender.
S2T-PO compares complete pages in the same context and uses changes in critic
value along each item's semantic identifier (SID) path to assign credit to
individual items and tokens. The resulting token advantages distinguish
decisions within a page while summing to the original page advantage.

S2T-PO improved session outcomes across five interactive benchmarks.
Removing token-level refinement reduced Total Reward on all three KuaiRand
settings, showing that credit assignment within an item contributed to the
gains. In a seven-day production A/B test against the GRPO-trained retrieval
policy, Advertiser Value rose by 2.56\% in mini-games and 9.36\%
in the novel reader, with exposure and cost up less than 1\% in each.
Kuaishou subsequently rolled out the policy to full production across
multiple advertising scenarios, retaining the existing ranking and
blending stages.

\begin{acks}
\begin{sloppypar}
This research was partially supported by the National Natural Science
Foundation of China (No.~62502404), the Hong Kong Research Grants Council
(Research Impact Fund No.~R1015-23, Collaborative Research Fund No.~C1043-24GF,
RGC Research Fellow Scheme No.~RFS2627-1S03, and General Research Fund Nos.\ 11218325
and 11212926), the Institute of Digital Medicine of City University of Hong
Kong (No.~9229503), and Kuaishou through the CCF-Kuaishou Large Model Explorer Fund
(No.~2025008) and the \mbox{Kuaishou University Cooperation Project}.
\end{sloppypar}
\end{acks}

\clearpage
\bibliographystyle{ACM-Reference-Format}
\balance
\bibliography{9Reference}

\appendix

\section{Properties of Session-to-Token Credit}
\label{app:pathwise_properties}

\subsection{Counterfactual Path Completeness}
\label{app:counterfactual_path_integral}
\label{app:hierarchical_conservation}

Let $X$ be the context, $\mathbf Y_w$ the complete candidate page,
and $\mathbf y_{w,k}$ the SID of item $k$. At depth
$\ell\in\{0,\ldots,L\}$, its partially revealed SID is
\begin{equation}
    \mathbf p_{w,k,\ell}
    =
    \bigl(
        y_{w,k,1},\ldots,y_{w,k,\ell},
        \underbrace{\mathtt{PAD},\ldots,\mathtt{PAD}}_{L-\ell}
    \bigr),
    \label{eq:app_partial_sid_tensor}
\end{equation}
where the revealed prefix is empty when $\ell=0$. The corresponding
critic input keeps every other item complete and replaces only row $k$
of the page-level SID tensor:
\begin{equation}
    \mathbf Y_{w,k}^{(\ell)}
    =
    \bigl(
        \mathbf y(i_{w,1}),\ldots,\mathbf y(i_{w,k-1}),
        \mathbf p_{w,k,\ell},
        \mathbf y(i_{w,k+1}),\ldots,\mathbf y(i_{w,N})
    \bigr).
    \label{eq:app_partial_page_tensor}
\end{equation}
The path starts with row $k$ fully masked at $\ell=0$ and ends
at $\mathbf Y_{w,k}^{(L)}=\mathbf Y_w$. Its critic values are
\begin{equation}
    q_{w,k,\ell}
    =
    Q\!\left(X,\mathbf Y_{w,k}^{(\ell)}\right),
    \qquad \ell=0,\ldots,L,
    \label{eq:app_value_path_short}
\end{equation}
for the masked-to-complete path of item $k$. In particular,
$q_{w,k,L}=q_w$ for every item in page $w$.

Revealing one token at a time gives the following sequence of
counterfactual pages for item $k$:
\begin{equation}
    \mathcal P_{w,k}
    =
    \left(
        \mathbf Y_{w,k}^{(0)},
        \mathbf Y_{w,k}^{(1)},
        \ldots,
        \mathbf Y_{w,k}^{(L)}
    \right).
    \label{eq:app_discrete_counterfactual_path}
\end{equation}
For a fixed context $X$, we measure the value change between two
adjacent pages on this path by
\begin{equation}
    \mathrm{d}Q_X(\mathbf Y,\mathbf Y')
    \equiv
    Q(X,\mathbf Y')-Q(X,\mathbf Y).
    \label{eq:app_discrete_value_differential}
\end{equation}
The edge at level $\ell$ of $\mathcal P_{w,k}$ reveals $y_{w,k,\ell}$,
so Equation~\eqref{eq:credit_assignment} assigns the following credit to that token:
\begin{equation}
    \Delta_{w,k,\ell}
    =
    \mathrm{d}Q_X
    \left(
        \mathbf Y_{w,k}^{(\ell-1)},
        \mathbf Y_{w,k}^{(\ell)}
    \right).
    \label{eq:app_discrete_edge_credit}
\end{equation}
Summing Equation~\eqref{eq:app_discrete_edge_credit} cancels every
intermediate value:
\begin{equation}
    \sum_{\ell=1}^{L}\Delta_{w,k,\ell}
    =
    \sum_{\ell=1}^{L}(q_{w,k,\ell}-q_{w,k,\ell-1})
    =
    q_{w,k,L}-q_{w,k,0}
    =
    \Delta_{w,k}.
    \label{eq:app_item_sid_conservation}
\end{equation}
The endpoints determine the total. Individual increments depend on
the reveal order and may have different signs. The coarse-to-fine SID
order associates each increment with its decoder decision.

\subsection{Conservation of Page Advantage}
\label{app:dual_conservation}
The shared scale is twice the mean absolute token credit across all
$NL$ decisions on pages in actor batch $\mathcal B_{\mathrm{act}}$,
subject to a floor $\epsilon_{\mathrm{scale}}=10^{-8}$ inside the maximum:
\begin{equation}
    Z=2\max\left(\epsilon_{\mathrm{scale}},
    \frac{\sum_{w\in\mathcal B_{\mathrm{act}},k,\ell}
        |\Delta_{w,k,\ell}|}{|\mathcal B_{\mathrm{act}}|NL}\right).
    \label{eq:app_credit_scale}
\end{equation}
Define the page mean as $\bar\Delta_w=(NL)^{-1}\sum_{k,\ell}\Delta_{w,k,\ell}$. Subtracting this mean and dividing by $Z$ gives the normalized residual:
\begin{equation}
    \delta_{w,k,\ell}
    =
    \frac{
        \Delta_{w,k,\ell}
        -\bar\Delta_w
    }{Z}.
    \label{eq:app_normalized_residual}
\end{equation}
The effective token advantage is
\begin{equation}
    \widetilde A_{w,k,\ell}
    =
    \frac{A_w}{NL}
    +
    \delta_{w,k,\ell}.
    \label{eq:app_effective_token_advantage}
\end{equation}

\begin{theorem}[Scalar credit-budget conservation]
\label{thm:app_dual_conservation}
For every complete page $w$ and any shared positive scale
$Z$,
\begin{equation}
    \sum_{k=1}^{N}\sum_{\ell=1}^{L}\delta_{w,k,\ell}=0,
    \qquad
    \sum_{k=1}^{N}\sum_{\ell=1}^{L}\widetilde A_{w,k,\ell}
    =A_w.
    \label{eq:app_dual_conservation}
\end{equation}
\end{theorem}

\begin{proof}
By the definition of $\bar\Delta_w$, the residuals sum to
\begin{align}
    \sum_{k,\ell}\delta_{w,k,\ell}
    &=\frac{\sum_{k,\ell}\Delta_{w,k,\ell}-NL\bar\Delta_w}{Z}=0.
    \label{eq:app_zero_sum_proof}
\end{align}
Summing over all token positions gives
\begin{align}
    \sum_{k=1}^{N}\sum_{\ell=1}^{L}\widetilde A_{w,k,\ell}
    &=
    \sum_{k=1}^{N}\sum_{\ell=1}^{L}
    \left(
        \frac{A_w}{NL}
        +\delta_{w,k,\ell}
    \right)
    \nonumber\\
    &=
    A_w.
\end{align}
\end{proof}

The local sign is positive for $\delta_{w,k,\ell}>-A_w/(NL)$.

\subsection{Fixed-Candidate Policy-Update Analysis}
\label{app:policy_signal_decomposition}

The actor holds the collected candidate pages fixed during each update.
Let $\mathcal U$ be the resulting set of valid SID decisions, where each
decision contains a prefix $h$, its collected token $y$, and a
stop-gradient credit $\widetilde A$. These fixed decisions define the following
empirical objective for the actor:
\begin{equation}
    \mathcal J_{\mathcal U}(\theta)
    =
    \frac{1}{|\mathcal U|}
    \sum_{(h,y,\widetilde A)\in\mathcal U}
    \widetilde A\log\pi_\theta(y\mid h).
    \label{eq:app_fixed_candidate_objective}
\end{equation}

Let $\theta_{\mathrm{old}}$ parameterize the frozen rollout decoder, so that
$\pi_{\mathrm{old}}=\pi_{\theta_{\mathrm{old}}}$. We evaluate the gradient on these fixed candidates
at the parameters of the frozen rollout policy.

\begin{proposition}[First-order fixed-candidate interpretation]
\label{prop:app_fixed_candidate_interpretation}
For $\epsilon_{\mathrm{clip}}>0$, the descent direction of the clipped
loss in Equation~\eqref{eq:policy_refinement} at
$\theta=\theta_{\mathrm{old}}$ equals the ascent direction of
$\mathcal J_{\mathcal U}$ evaluated at the same reference parameters:
\begin{equation}
    -\left.\nabla_\theta\mathcal L_{\mathrm{clip}}\right|_{\theta_{\mathrm{old}}}
    =
    \left.\nabla_\theta\mathcal J_{\mathcal U}(\theta)
    \right|_{\theta_{\mathrm{old}}}.
    \label{eq:app_first_order_equivalence}
\end{equation}
\end{proposition}

\begin{proof}
At $\theta=\theta_{\mathrm{old}}$, every relative decoder probability is
$\rho=1$, which lies in the interior of the clipping interval. The clipped
and unclipped branches therefore have the same local derivative. Moreover,
$\nabla_\theta\rho|_{\theta_{\mathrm{old}}}
=\nabla_\theta\log\pi_\theta(y\mid h)|_{\theta_{\mathrm{old}}}$.
Equation~\eqref{eq:app_first_order_equivalence} follows by averaging over all decisions in $\mathcal U$.
\end{proof}

Let $\mathbf s_{w,k,\ell}$ be the gradient of the log probability
of the selected token $y_{w,k,\ell}$ given its prefix $h_{w,k,\ell}$,
evaluated at $\theta_{\mathrm{old}}$. The first-order direction
for page $w$ decomposes as
\begin{equation}
\begin{aligned}
    \mathbf g_w
    &={}
    \sum_{k=1}^{N}\sum_{\ell=1}^{L}
    \widetilde A_{w,k,\ell}\mathbf s_{w,k,\ell}\\
    &=
    \frac{A_w}{NL}
    \sum_{k=1}^{N}\sum_{\ell=1}^{L}
    \mathbf s_{w,k,\ell}
    +
    \sum_{k=1}^{N}\sum_{\ell=1}^{L}
    \delta_{w,k,\ell}\mathbf s_{w,k,\ell}.
    \label{eq:app_fixed_candidate_decomposition}
\end{aligned}
\end{equation}
The first component broadcasts the page credit uniformly over its
collected SID decisions, whereas the second differentiates their updates
using pathwise attribution. Although the residual coefficients sum to
zero, their score vectors generally differ, so the local correction need
not vanish. The proposition characterizes the update on fixed candidates at the
frozen reference policy.

On KuaiRand-Pure, we evaluated the two gradient components on matched
batches at the reference policy, omitting the KL term. The mean norm ratio
of the residual component to the page component was $0.63$, and the mean
cosine similarity between the combined and page gradients was $0.86$.

\section{Critic Training Objective}
\label{app:training_diagnostics}
\label{app:critic_calibration}

The complete-session return $R_t$ remains the primary supervision through
Equation~\eqref{eq:critic_training}. Pathwise attribution additionally evaluates
a structured sequence of states in which one item is PAD-filled and its SID
is progressively restored. To obtain reliable and comparable values along
this sequence, we augment page regression with return-conserving item and
prefix calibration.

For critic $Q_c$, the relevant value differences are
\begin{equation}
    \left\{
    \begin{aligned}
        d_{t,k}^{(c)}
        &=Q_c(X_t,\mathbf Y_t)-Q_c(X_t,\mathbf Y_{t,k}^{(0)}),\\
        d_{t,k,\ell}^{(c)}
        &=Q_c(X_t,\mathbf Y_{t,k}^{(\ell)})
          -Q_c(X_t,\mathbf Y_{t,k}^{(\ell-1)}).
    \end{aligned}
    \right.
    \label{eq:app_calibration_differences}
\end{equation}
Here, $\mathbf Y_t$ is the complete displayed page, and
$\mathbf Y_{t,k}^{(\ell)}$ is the partially revealed page defined
in Equation~\eqref{eq:app_partial_page_tensor}.

Let $e_{t,k}\geq 0$ be the observed evidence for item $k$. In KuaiSim,
we clip item rewards at zero. In Agent4Rec, we add the alignment and
watch indicators and the item rating divided by five, using zero if
no rating is provided. For $E_t=\sum_{j=1}^{N}e_{t,j}$, we set
\begin{equation}
    \alpha_{t,k}=
    \begin{cases}
        e_{t,k}/E_t, & E_t>0,\\
        1/N, & E_t=0.
    \end{cases}
    \label{eq:app_evidence_normalization}
\end{equation}
Thus $\sum_k\alpha_{t,k}=1$, and the discounted return is allocated
proportionally to evidence, with uniform allocation when there is none.
The item and prefix calibration targets are
\begin{equation}
    \widetilde R_{t,k}=\alpha_{t,k}R_t,
    \qquad
    \widetilde R_{t,k,\ell}=\frac{\widetilde R_{t,k}}{L},
    \qquad
    \sum_{k,\ell}\widetilde R_{t,k,\ell}=R_t.
    \label{eq:app_path_calibration_targets}
\end{equation}
The equal decomposition across valid SID positions provides a neutral
calibration reference while preserving the complete-session return.
The item and prefix calibration terms use robust regression:
\begin{equation}
    \left\{
    \begin{aligned}
        \mathcal L_{\mathrm{item}}^{(c)}
        &=\mathbb E\!\left[
            \operatorname{Huber}(d_{t,k}^{(c)}-\widetilde R_{t,k})
          \right],\\
        \mathcal L_{\mathrm{prefix}}^{(c)}
        &=\mathbb E\!\left[
            \operatorname{Huber}(d_{t,k,\ell}^{(c)}-\widetilde R_{t,k,\ell})
          \right].
    \end{aligned}
    \right.
    \label{eq:app_path_calibration_losses}
\end{equation}

We also preserve the relative ordering induced by the calibrated item
targets. For valid item pairs, let
$s_{t,k,k'}=\operatorname{sign}(\widetilde R_{t,k}-\widetilde R_{t,k'})$.
The pairwise ranking term for critic $c$ is
\begin{equation}
    \mathcal L_{\mathrm{rank}}^{(c)}
    =
    \mathbb E_{t,k,k'}
    \left[
        \operatorname{softplus}
        \bigl(-s_{t,k,k'}(d_{t,k}^{(c)}-d_{t,k'}^{(c)})\bigr)
    \right].
    \label{eq:app_critic_rank_loss}
\end{equation}
The complete objective for member $c$ is
\begin{equation}
\begin{aligned}
    \mathcal L_{\mathrm{critic}}^{(c)}
    ={}&\mathcal L_{\mathrm{page}}^{(c)}
    +\lambda_{\mathrm{item}}\mathcal L_{\mathrm{item}}^{(c)}
    +\lambda_{\mathrm{prefix}}\mathcal L_{\mathrm{prefix}}^{(c)}\\
    &+\lambda_{\mathrm{rank}}\mathcal L_{\mathrm{rank}}^{(c)}.
\end{aligned}
    \label{eq:app_complete_critic_objective}
\end{equation}
Page regression remains the dominant component. The auxiliary terms improve
critic consistency over the structured partial states used by pathwise
attribution, and the ranking term preserves their relative item-level
ordering. Their coefficients are fixed across experiments. During actor
training, item and token credits are recomputed from adjacent critic values;
therefore, hierarchical telescoping is guaranteed by the finite-difference
construction.
Table~\ref{tab:critic_objective_ablation} in Section~\ref{sec:ablation} compares the supervision variants.

\begin{samepage}
\section{Discrete-Page Policy-Gradient Comparison}
\label{app:discrete_page_pg}

We compare updates with a compact TIGER backbone on KuaiRand-Pure.
The sampler draws a page of six items directly from the SID trie,
excluding items in the history and earlier slots. At each decoding
step it normalizes over legal next tokens. The ordered-page
probability is the product of the 24 conditional probabilities.
Joint-page PG applies PPO clipping to the ratio of the current and
frozen policies' page probabilities.

\end{samepage}

All updates start from the same checkpoint and train for one actor epoch.
The page advantage is the Monte Carlo
return-to-go ($\gamma=0.9$) minus a frozen state-only baseline.
The raw and legal token updates distribute that advantage uniformly;
the legal token and joint-page updates match the gradient scale at
the reference policy. The residual variant adds centered pathwise credit
to the raw-token update with the same supervision. Evaluator B is a
separately trained response model with the architecture of evaluator A.
The comparison uses 256 training sessions and 128 held-out users,
with three minibatch-order seeds and three evaluation repetitions per user.
Table~\ref{tab:discrete_page_pg} summarizes the matched comparison using
a shared rollout collection.

\smallskip
\noindent\begin{minipage}{\columnwidth}
\centering
\captionof{table}{Policy-gradient updates under direct stochastic
SID sampling on KuaiRand-Pure. Disc. and Total denote discounted and
undiscounted session returns, respectively.}
\label{tab:discrete_page_pg}
\small
\begin{tabular*}{\columnwidth}{@{\extracolsep{\fill}}lrrrr@{}}
\toprule
& \multicolumn{2}{c}{Evaluator A} & \multicolumn{2}{c}{Evaluator B} \\
\cmidrule(lr){2-3}\cmidrule(lr){4-5}
Update & Disc. & Total & Disc. & Total \\
\midrule
Frozen base & 2.2946 & 4.6568 & 2.7471 & 5.8039 \\
Raw token & 2.2988 & 4.6692 & 2.7499 & 5.8123 \\
Legal token & 2.3056 & 4.6891 & 2.7528 & 5.8233 \\
Joint-page PG & 2.3016 & 4.6771 & 2.7561 & 5.8287 \\
\textbf{Raw token + residuals} & \textbf{2.3226} & \textbf{4.7378} & \textbf{2.7719} & \textbf{5.8946} \\
\bottomrule
\end{tabular*}
\end{minipage}

\smallskip
In Table~\ref{tab:discrete_page_pg}, the legal-token and joint-page
updates yield similar returns. Relative to joint-page PG, the pathwise residual
variant improves mean discounted return by $0.0210$ under evaluator A
and by $0.0158$ under the separately trained evaluator B.

\end{document}